\documentclass[sigconf]{acmart}
\renewcommand\footnotetextcopyrightpermission[1]{}

\AtBeginDocument{
  }

\usepackage{multirow}
\usepackage{makecell}
\usepackage{subcaption}

\setcopyright{acmlicensed}

\begin{document}

\title{Customizing Agents from Past Trajectories: An Interaction Design Space and Self-Grounded Probe}

\author{Ningzhi Tang}
\authornote{The work was completed during the author's internship at Google.}
\affiliation{
  \institution{University of Notre Dame}
  \city{Notre Dame}
  \state{IN}
  \country{USA}
}
\email{ntang@nd.edu}

\author{Runxiang Cheng}
\affiliation{
  \institution{Google}
  \city{San Jose}
  \state{CA}
  \country{USA}
}
\email{chengsam@google.com}

\author{Alan Ross}
\affiliation{
  \institution{Google}
  \city{San Francisco}
  \state{CA}
  \country{USA}
}
\email{alanmross@google.com}

\author{Andrew Macvean}
\affiliation{
  \institution{Google}
  \city{Kirkland}
  \state{WA}
  \country{USA}
}
\email{amacvean@google.com}

\author{Tao Dong}
\affiliation{
  \institution{Google}
  \city{San Jose}
  \state{CA}
  \country{USA}
}
\email{taodong@google.com}

\renewcommand{\shortauthors}{Tang~\emph{et al.}}

\begin{abstract}
Developers increasingly customize their AI coding agents by mining past session trajectories to generate rules in agent context files (e.g., \texttt{AGENTS.md}) and skills. While the technical pipeline for this is well explored, the interaction design of deploying such pipelines to users remains under-examined. Based on analysis of 10 deployed systems and contextual interviews with 6 practitioners, we constructed an interaction design space of 6 layers and 16 dimensions. To make the space concrete, relatable, and actionable, we designed a self-grounded runnable probe that automatically generates a website that populates each dimension with interactive examples from users' own local agent session logs, allowing users to compare design choices against their own lived experiences using coding agents. We assessed the design space's descriptive power and the probe's grounding effect through a formative evaluation with 5 practitioners, revealing divergent design rationales and systematic gaps across existing practices.
\end{abstract}



\begin{teaserfigure}
\centering
\includegraphics[width=\textwidth]{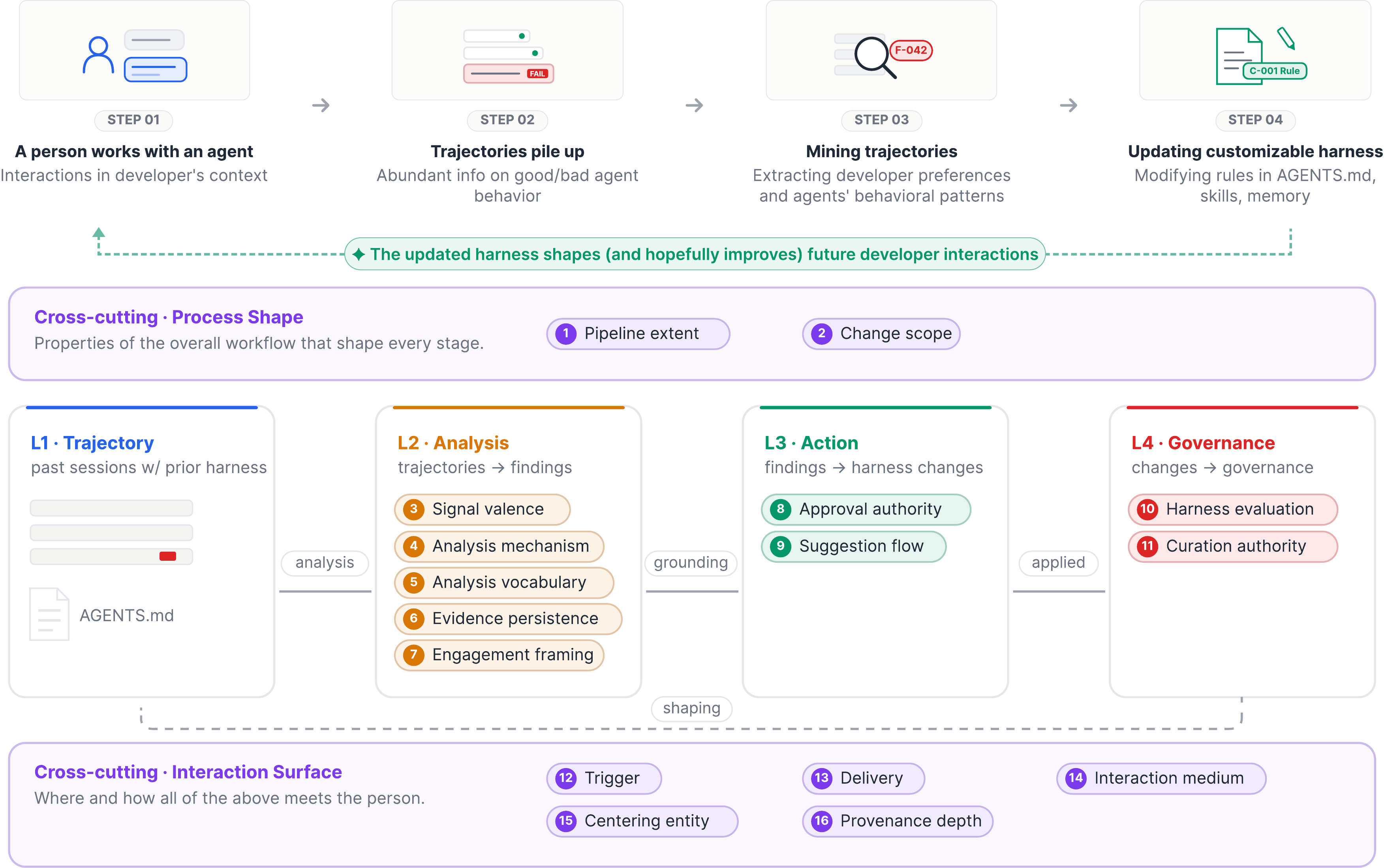}
\caption{The trajectory-grounded agent harness customization pipeline (top) and the interaction space mapping its design choices (bottom), organized into 6 layers (2 cross-cutting and 4 sequential layers following the data flow) and 16 dimensions.}
\label{fig:design-space}
\end{teaserfigure}

\maketitle

\section{Introduction}

AI coding agents are increasingly embedded in developers' daily workflows~\cite{tang2026programming, li2025rise, fang2026conversation}, creating growing demand for agents that adapt to their working practices. To achieve this, developers customize their agent harness through configuration artifacts such as \texttt{AGENTS.md}, custom skills, and memory to encode desired behaviors, enforce team conventions, and improve efficiency~\cite{Dong2026Taxonomy, Jiang2025CursorRules, Chatlatanagulchai2025AgentREADMEs}. A promising direction is \textit{trajectory-grounded customization} (Figure~\ref{fig:design-space} top): as developers work with agents, rich data accumulates across past sessions about where the agent works well and where it fails. Emerging tools mine such trajectory data to extract developer preferences and agent behavioral patterns and then generate candidate rules that shape future interactions~\cite{Li2026CODESKILL, self_improving_proactive, claude_reflect}. This iterative reshaping of AI behavior through customizing configuration artifacts represents a new site for end-user development~\cite{Barricelli2019EnduserDE} and human-AI alignment~\cite{shen2024towards}.

The technical side of this promise has received substantial attention. Automated systems have been proposed to distill trajectories into transferable skills and self-evolving configurations~\cite{Yang2026SkillOptES, Ni2026Trace2SkillDT, Lin2025AutoSkillHO}, aiming to achieve ``recursive self-improvement (RSI)''~\cite{weng2026harness, yin2025godel}. However, these systems do not remove the need for human judgment. For example, developers must still judge whether a suggested rule reflects a genuine recurring problem or a one-off case, resolve conflicts between newly proposed and existing rules, and decide when accumulated content has grown stale and should be pruned. The interaction design that would support these judgments remains under-characterized, and existing systems make widely divergent choices.\looseness=-1

To understand and address this gap, we conducted a multi-phase empirical investigation at Google. Through contextual interviews and artifact analysis, we observed that multiple teams within Google had independently built trajectory-grounded customization workflows. Despite similar organizational contexts, they arrived at widely divergent designs for how findings reach users, who approves changes, and how rules are maintained over time. Publicly deployed systems showed similar variations. These observations revealed an emerging practice of end-user AI development, hindered by the lack of a shared vocabulary for reasoning about interaction design choices.

Our work makes three contributions:

\begin{enumerate}
\item \textbf{A preliminary interaction design space} of 6 layers and 16 dimensions (Figure~\ref{fig:design-space} bottom), constructed from artifact analysis of 10 deployed systems (including 3 internal systems spanning distinct deployment contexts) and contextual interviews with 6 practitioners. The space provides a structured vocabulary for reasoning about interaction choices across the full trajectory-to-customization pipeline.

\item \textbf{A self-grounded runnable probe} that serves as an instrument to interrogate and evolve the design space. The probe ingests users' past trajectories to generate comparative prototypes populated with their own data, transforming abstract dimensions into concrete, personally relatable examples that surface gaps in current practice and design trade-offs.

\item \textbf{A formative evaluation} with 5 practitioners, confirming the design space's descriptive fit and discriminative power, demonstrating the probe's effectiveness in grounding design discussions in practitioners' agent workflows, surfacing both divergent design rationales across dimensions and systematic gaps in current practice.
\end{enumerate}

\section{Related Work}

\subsection{Trajectory-Grounded Agent Harness Customization}

As agents become embedded in daily development workflows, a growing body of work mines past trajectories to improve agent behavior. Early work demonstrated that agents can autonomously build skill libraries from experience in open-ended environments~\cite{Wang2024Voyager} and extract reusable insights from task trajectories without parameter updates~\cite{Zhao2024ExpeL, Wang2025AWM}. More recent systems extend these approaches to software engineering by extracting, merging, and curating skills from agent trajectories~\cite{Yang2026SkillOptES, Ni2026Trace2SkillDT, Li2026CODESKILL}, while community tools pursue autonomous RSI loops~\cite{weng2026harness, yin2025godel}. Researchers have also characterized the configuration artifacts: large-scale studies catalog the structure and content of agent context files such as \texttt{AGENTS.md}~\cite{Chatlatanagulchai2025AgentREADMEs} and measured their impact on agent efficiency~\cite{Lulla2026AgentsMdEfficiency}, while taxonomies of agent rules~\cite{Dong2026Taxonomy, Jiang2025CursorRules} and analyses of developer-agent misalignment~\cite{Tang2026Misalignment} characterize gaps between developer intent and agent behavior. Meanwhile, deployed products already surface trajectory analyses to users in varied forms, from static reports and reflective memory curation to real-time misbehavior detection~\cite{Nanda2026Wink, claude_dreams, Williams2026MonitorMisalignment}.

Customizing agent behavior through configuration artifacts is a form of end-user development~\cite{nardi1990spreadsheet, Barricelli2019EnduserDE}, in which developers incrementally shape AI behavior without modifying the underlying model. Prior work on software customization has identified triggers and barriers that govern when and why users modify their tools~\cite{Mackay1991Triggers, ko2004six}. Yet existing research focuses either on the technical pipeline or on characterizing the resulting artifacts and agent behaviors; the interaction design choices remain unexamined. Our work maps this interaction layer, treating the deployed systems above as empirical data rather than building another pipeline.

\subsection{Design Spaces and Probes in HCI}

Design space mapping is an established HCI method for structuring and sharing design knowledge, with early examples including the morphological analysis of input devices~\cite{Card1991DesignSpace}. Recent work maps design spaces for intelligent writing assistants~\cite{Lee2024WritingAssistants} and LLM-based programming support in CS education~\cite{Kim2026LLMEducation}. Design spaces are particularly useful when practices are diverse, stakeholder needs vary, and prescriptive guidelines would be premature, as in the trajectory-to-customization domain we study.

To make our design space concrete, relatable, and actionable, we drew on the tradition of probes in HCI, including cultural probes~\cite{Gaver1999DesignCP}, which use open-ended materials to elicit participants' experiences, and technology probes~\cite{Hutchinson2003TechnologyPI}, which deploy functional prototypes to understand user needs and inspire design possibilities. Our probe adopts this role as an experiential research artifact, but differs in its instantiation: rather than presenting all participants with the same fixed examples, it automatically populates the design space with examples from each participant's own trajectory data. Carroll~\emph{et al.}~\cite{Carroll2026WhatHT} identify a related approach in scenario-based design, where \textit{tailored scenarios}~\cite{brown2015tailored} embed participants' own contexts into predefined scenarios to increase authenticity; our probe applies this principle to an entire interactive design space.
\section{Constructing the Design Space}

\subsection{Data Sources}
\label{sec:data_sources}

To synthesize a design space from real-world practices, we took a mixed-method approach combining artifact analysis of deployed systems and contextual interviews with their builders.

\begin{table*}[t]
\caption{Systems included in our artifact analysis, comprising 3 anonymized internal systems at Google and 7 public systems.}
\label{tab:systems}
\small
\begin{tabular}{l l p{9.5cm}}
\toprule
\textbf{System} & \textbf{Source} & \textbf{Description} \\
\midrule
Hermes Agent~\cite{hermes_agent} & Nous Research & Learns from experience by creating and refining skills during use, while preserving reusable knowledge across sessions in structured memory. \\[12pt]
{\begin{tabular}[t]{@{}l@{}} Claude Code\\ \texttt{/insights}~\cite{claude_code_insights} \end{tabular}} & Anthropic & Analyzes recent session history and generates an interactive HTML report of usage patterns, friction, and suggested \texttt{CLAUDE.md} rules. \\[12pt]
claude-reflect~\cite{claude_reflect} & Community & Captures user corrections into a scored queue, then lets users review and promote approved learnings to configuration files. \\[12pt]
Claude's Dreams~\cite{claude_dreams} & Anthropic & Consolidates past sessions and memory into a refreshed memory store, merging duplicates, replacing stale entries, and surfacing new insights. \\[12pt]
\begin{tabular}[t]{@{}l@{}} Self-Improving +\\ Proactive Agent~\cite{self_improving_proactive} \end{tabular} & Community & Captures corrections and repeated successful patterns during use, then periodically consolidates recurring lessons into persistent local memory. \\[12pt]
Latitude~\cite{latitude} & Latitude & Discovers and clusters failures across production traces, tracks them through resolution, and turns annotated failures into regression evals. \\[12pt]
Paxel~\cite{paxel} & Y Combinator & Produces a builder profile from agent transcripts, summarizing the user's behavioral archetypes, decision patterns, and growth recommendations. \\
\midrule
System A (Personal) & Internal & Captures inline user feedback during sessions; findings and improvement suggestions accumulate in a spreadsheet that the user periodically reviews to refine their harness. \\[12pt]
System B (Team) & Internal & A two-stage team workflow: members submit per-session trajectory analyses, optionally with ratings or comments, and a curator periodically consolidates them into updates to shared agent skills. \\[12pt]
System C (Audit) & Internal & Audits agent trajectories in the background, surfacing behavior findings and rule/skill proposals, and asking users which flagged issues actually matter. \\
\bottomrule
\end{tabular}
\end{table*}

\textbf{System corpus.}
We purposively sampled 10 systems in active use that analyze agent session trajectories to provide insights to developers, and in some cases, agents themselves. We sought variation in deployment contexts and interaction approaches rather than exhaustive coverage. 
All candidates were manually reviewed for inclusion. The corpus comprises 3 internal systems in three distinct deployment contexts (personal customization refinement, team-level skill refinement, and agent evaluation), as well as 7 public systems spanning commercial products, built-in agent features, and community-built skills (Table~\ref{tab:systems}). For each system, we analyzed available documentation, product interfaces, and source code where accessible. Two internal systems were built by interview participants, providing firsthand access to design rationales unavailable from documented artifacts alone.

\textbf{Contextual interviews.}
We interviewed 6 power users (P1--P6) in 50-minute semi-structured sessions, all of whom regularly customized their agent harness, and recruited one additional participant (P7) for formative evaluation (Section~\ref{sec:formative_evaluation}), as summarized in Table~\ref{tab:participants}. 
Both studies were conducted within a corporate setting, where university IRB review was not required. Both followed Google's research governance and ethics standards, with voluntary participation and informed consent (Appendix~\ref{app:ethics}).

The interview participants included 3 user experience (UX) professionals and 3 software engineers, all full-time Google employees.
Two participants had built trajectory-to-customization pipelines included in our system corpus: P1 built System~A (Personal), and P4 built System~B (Team). The remaining four had extensive customization practices but had not built end-to-end pipelines, providing perspectives on individual workflows, unmet needs, and adoption barriers.
All participants reported at least 6 months of experience using coding agents and rated their customization frequency as at least ``often.'' Each session combined a walkthrough of participants' actual customization artifacts (e.g., \texttt{AGENTS.md}, custom skills) with semi-structured questions about their workflows, challenges, trajectory-analysis practices, and automation pipelines. Full recruitment criteria and interview protocols are provided in Appendix~\ref{app:contextual_interviews}.\looseness=-1

\begin{table*}[ht]
\caption{Overview of participant characteristics and participation in the contextual interviews (Section~\ref{sec:data_sources}) and formative evaluation (Section~\ref{sec:formative_evaluation}). System Built indicates which internal system from Table~\ref{tab:systems} the participant developed.}
\label{tab:participants}
\small
\begin{tabular}{lllcc}
\toprule
\textbf{ID} & \textbf{Role} & \textbf{System Built} & \textbf{Contextual Interview} & \textbf{Formative Evaluation} \\
\midrule
P1 & UX Researcher & System A (Personal) & \checkmark & \checkmark \\
P2 & UX Designer & -- & \checkmark & -- \\
P3 & UX Researcher & -- & \checkmark & \checkmark \\
P4 & Software Engineer & System B (Team) & \checkmark & \checkmark \\
P5 & Software Engineer & -- & \checkmark & -- \\
P6 & Software Engineer & -- & \checkmark & \checkmark \\
P7 & Software Engineer & System C (Audit) & -- & \checkmark \\
\bottomrule
\end{tabular}
\end{table*}

\subsection{Design Space Derivation}
\label{sec:design-space-derivation}

The first author conducted an inductive qualitative analysis~\cite{Thomas2006AGI} of the system corpus and interview data to identify an initial set of candidate dimensions and options. During analysis, we noted recurring interaction choices that varied across systems or participants, such as when analysis was initiated, where findings were stored, and who approved resulting changes. We treated these as candidate dimensions when they represented interaction-design choices rather than purely technical implementation details, and generalized beyond a single system. Interview data helped identify distinctions not visible from artifacts alone and explain the design rationales behind observed system choices.

We used the trajectory-to-customization data flow as an organizing scaffold, structuring the space around the progression from trajectories to findings, customization changes, and subsequent governance, while allowing for cross-cutting dimensions that shape interaction across stages. We maintained an annotation matrix assigning each of the 10 systems a value to every candidate dimension and a rationale for each assignment. Two authors of the paper iteratively revised, merged, or split dimensions and options, clarified their definitions and boundaries, and reorganized dimensions across layers. These revisions aimed to improve \textit{descriptive fit} by ensuring that the observed variation could be represented without ambiguous or poorly fitting cases.

The resulting design space comprises 16 dimensions organized into four sequential layers (Table~\ref{tab:design-space-1}) and two cross-cutting layers (Table~\ref{tab:design-space-2}). The four sequential layers represent stages in the trajectory-to-customization data flow, although a given workflow need not traverse all four: \textit{Trajectory} provides the input substrate, \textit{Analysis} turns trajectories into findings, \textit{Action} turns findings into harness customization changes, and \textit{Governance} evaluates and maintains those changes over time. \textit{Process Shape} and \textit{Interaction Surface} capture properties that cut across these stages. In Section~\ref{sec:tradeoffs}, we draw on the formative evaluation to examine representative dimensions in greater depth, highlighting their design trade-offs and the stakeholder rationales behind different choices.

\begin{table*}[ht]
\caption{The interaction design space (Part 1): sequential layers following the data flow (D3–D11). \textsuperscript{$\dagger$} marks dimensions permitting multiple values.}
\label{tab:design-space-1}
\small
\begin{tabular}{@{} c l p{11.5cm} @{}}
\toprule
\textbf{\#} & \textbf{Dimension} & \textbf{Options} \\

\midrule
\multicolumn{3}{@{}l}{\textbf{Layer 1: Trajectory}
\hfill \textit{The raw material: past sessions and the harness that produced them.}} \\
\multicolumn{3}{@{}l}{\textit{This layer carries no dimensions; it is the substrate the other layers read from.}} \\

\midrule
\multicolumn{3}{@{}l}{\textbf{Layer 2: Analysis}
\hfill \textit{How trajectories are turned into findings about agent behavior.}} \\
\addlinespace[2pt]

3 & Signal valence\textsuperscript{$\dagger$}
  & \textit{What kinds of behavior the analysis extracts.} \\
  & & \texttt{friction}: failures, inefficiencies, and undesired behavior \\
  & & \texttt{success}: effective patterns worth preserving or generalizing \\
\addlinespace[2pt]

4 & Analysis mechanism\textsuperscript{$\dagger$}
  & \textit{How friction or suggestions are derived from trajectories.} \\
  & & \texttt{deterministic}: rules, patterns, or metrics \\
  & & \texttt{model\_judged}: an LLM reads and interprets trajectories \\
  & & \texttt{human\_reported}: people flag issues themselves \\
\addlinespace[2pt]

5 & Analysis vocabulary
  & \textit{Whether findings are named within a fixed scheme.} \\
  & & \texttt{closed\_taxonomy}: predefined categories of good and bad behavior \\
  & & \texttt{open\_ended}: the analyzer describes issues freely \\
\addlinespace[2pt]

6 & Evidence persistence
  & \textit{Whether analysis findings exist as a durable artifact.} \\
  & & \texttt{ephemeral}: findings live only in model context or chat and vanish after the session \\
  & & \texttt{persisted}: findings are stored in an inspectable artifact such as a sheet or interface \\
\addlinespace[2pt]

7 & Engagement framing
  & \textit{The affective register in which findings are presented to the person.} \\
  & & \texttt{utilitarian}: plain instrumental reporting oriented to action \\
  & & \texttt{reflective}: narrative, playful, or identity-oriented presentation inviting self-understanding \\

\midrule
\multicolumn{3}{@{}l}{\textbf{Layer 3: Action}
\hfill \textit{How findings become actual changes to the harness.}} \\
\addlinespace[2pt]

8 & Approval authority
  & \textit{Who must consent before a suggested change takes effect.} \\
  & & \texttt{none}: changes take effect without human approval \\
  & & \texttt{affected\_user}: the person whose harness changes approves it \\
  & & \texttt{delegated\_curator}: an assigned person other than, or on behalf of, affected users approves \\
\addlinespace[2pt]

9 & Suggestion flow
  & \textit{The temporal shape a suggestion travels from generation to final decision.} \\
  & & \texttt{immediate}: each suggestion is decided as it arrives \\
  & & \texttt{pooled}: suggestions accumulate in an intermediate store; a periodic pass reviews them in aggregate \\

\midrule
\multicolumn{3}{@{}l}{\textbf{Layer 4: Governance}
\hfill \textit{How applied changes are evaluated and kept healthy over time.}} \\
\addlinespace[2pt]

10 & Harness evaluation
  & \textit{Whether applied harness changes are themselves evaluated against later trajectories.} \\
  & & \texttt{none}: changes are never revisited after application \\
  & & \texttt{usage\_tracked}: invocation or reference counts of changed items are visible \\
  & & \texttt{outcome\_tracked}: effects on tokens, time, or task success are visible \\
\addlinespace[2pt]

11 & Curation authority
  & \textit{Who initiates and approves the cleanup of already-applied content.} \\
  & & \texttt{none}: content accumulates; nothing is merged or pruned \\
  & & \texttt{human\_directed}: a person initiates cleanup and approves the result \\
  & & \texttt{autonomous}: the system consolidates; humans at most inspect afterward \\

\bottomrule
\end{tabular}
\end{table*}

\begin{table*}[t]
\caption{The interaction design space (Part 2): cross-cutting dimensions that shape the entire workflow (D1–D2, D12–D16). \textsuperscript{$\dagger$} marks dimensions permitting multiple values.}
\label{tab:design-space-2}
\small
\begin{tabular}{@{} c l p{11.5cm} @{}}
\toprule
\textbf{\#} & \textbf{Dimension} & \textbf{Options} \\

\midrule
\multicolumn{3}{@{}l}{\textbf{Cross-cutting: Process Shape}
\hfill \textit{Properties of the overall workflow that shape every stage.}} \\
\addlinespace[2pt]

1 & Pipeline extent
  & \textit{What the workflow ultimately produces.} \\
  & & \texttt{analysis\_only}: findings about agent behavior for human understanding \\
  & & \texttt{practice\_guidance}: recommendations aimed at changing the human's own working practice \\
  & & \texttt{harness\_change}: findings are carried into modifications of harness \\
\addlinespace[2pt]

2 & Change scope
  & \textit{How widely an applied change propagates.} \\
  & & \texttt{personal}: one user's setup \\
  & & \texttt{team\_shared}: a shared team artifact \\
  & & \texttt{platform\_wide}: org-level defaults \\

\midrule
\multicolumn{3}{@{}l}{\textbf{Cross-cutting: Interaction Surface}
\hfill \textit{Where and how all of the above meets the person.}} \\
\addlinespace[2pt]

12 & Trigger\textsuperscript{$\dagger$}
  & \textit{What initiates trajectory analysis.} \\
  & & \texttt{user\_initiated}: a person explicitly requested analysis \\
  & & \texttt{inline\_signal}: lightweight in-session markers (boo/yay, thumbs) from a person \\
  & & \texttt{event\_triggered}: fired by system detection (e.g., failure, success, or user correction) \\
  & & \texttt{scheduled}: a background job runs on a cadence \\
\addlinespace[2pt]

13 & Delivery\textsuperscript{$\dagger$}
  & \textit{How analysis results reach the person relative to their workflow.} \\
  & & \texttt{blocking}: the person requests analysis and waits for the result in session \\
  & & \texttt{notified}: results arrive proactively through a push channel such as a digest or alert \\
  & & \texttt{ambient}: results accumulate in a known place; the person checks at their own pace, unprompted \\
\addlinespace[2pt]

14 & Interaction medium
  & \textit{Where analysis results live and are acted on.} \\
  & & \texttt{chat}: results appear only in the conversation \\
  & & \texttt{working\_artifacts}: docs, sheets, or repo files read and written by agent \\
  & & \texttt{dedicated\_interface}: a purpose-built dashboard or app \\
\addlinespace[2pt]

15 & Centering entity\textsuperscript{$\dagger$}
  & \textit{The objects the interface organizes information around.} \\
  & & \texttt{trajectory}: sessions or run logs as the unit \\
  & & \texttt{behavior}: the human's own behavior and profile \\
  & & \texttt{friction\_event}: individual detected problems \\
  & & \texttt{recommendation}: proposed changes awaiting decision \\
  & & \texttt{harness\_artifact}: the skill, rule, or memory itself \\
\addlinespace[2pt]

16 & Provenance depth
  & \textit{How far back a user can trace from what they see.} \\
  & & \texttt{action\_only}: the suggestion or finding is shown without linked support \\
  & & \texttt{evidence\_linked}: the user can reach the underlying analysis findings \\
  & & \texttt{trajectory\_linked}: the user can reach the raw trajectory spans behind the findings \\

\bottomrule
\end{tabular}
\end{table*}

\section{Self-Grounded Runnable Probe}
\label{sec:runnable_probe}

The design space provides a structured vocabulary for trajectory-grounded customization, but its dimensions remain difficult to evaluate in the abstract. Textual definitions alone require users to translate design alternatives into situations from their own work, adding effort in a domain where customization is already constrained by limited time and difficulty making decisions~\cite{Mackay1991Triggers}. We therefore designed a self-grounded runnable probe that \textbf{transforms the design space from an abstract framework into interactive, grounded design alternatives}: an interactive website generated for each user, in which dimensions are illustrated with examples drawn from the user's own agent session trajectories. By grounding these alternatives in recognizable experiences, the probe reduces the distance between an abstract dimension and what each choice would mean in practice.

\subsection{Design Rationale}
\label{sec:rationale}

Drawing on the tradition of technology probes~\cite{Hutchinson2003TechnologyPI}, the probe serves three goals adapted to our context: helping practitioners understand the design space, eliciting reactions that reveal their priorities and trade-offs, and inspiring ideas for their own systems. We pursue these goals through two complementary strategies to make the design space both \textit{concrete} and \textit{personally relevant}.

\textbf{Operationalization through comparative prototypes.}
Dimension names and option labels describe the available choices, but not how those choices look in practice. We therefore represent each dimension on the generated website with a lightweight comparative prototype. Where appropriate, practitioners can interact with alternatives, e.g., by switching between analysis vocabularies (D5) or revealing additional levels of provenance (D16). For dimensions not well suited to lightweight interaction (e.g., D2, D6), we use visual illustrations instead. These prototypes are not intended as production interfaces; rather, they make the alternatives concrete enough to elicit practitioners' preferences and perceived trade-offs.

\textbf{Self-grounded instantiation.}
Predefined examples would still require practitioners to imagine how the alternatives relate to their own work. We therefore ground the prototypes in examples drawn from the practitioner's own sessions, including agent behavior analyses, rule recommendations, and supporting evidence. The same examples can then be shown across different design alternatives. For example, the same rule recommendation can be presented with different levels of evidence provenance (D16) or in different suggestion flows (D9). This allows practitioners to evaluate design choices against their own experience rather than hypothetical examples.

\subsection{Probe Execution}

Users send a single prompt to their coding agent (e.g., Claude Code, Codex, Antigravity), directing it to a predefined instruction file (e.g., ``Follow \texttt{AGENT\_INSTRUCTIONS.md} to generate the required data and launch the server for me.''). The agent then executes the following three stages autonomously, completing in approximately 2--3 minutes.

\textbf{Stage 1: Trajectory ingestion.}
The agent runs Python scripts to read its local session transcripts and parse any existing harness customization files (e.g., \texttt{AGENTS.md}, skill files) on the user's development machine.\looseness=-1

\textbf{Stage 2: Schema-validated analysis.}
The agent analyzes the ingested sessions and produces structured data for the interactive website according to a predefined JSON schema. The schema defines three core object types: \textit{findings} (friction or success episodes with supporting evidence), \textit{suggestions} (session-level recommendations and consolidated cross-session changes), and \textit{rule assessments} (usage and curation information for existing harness content). Different dimensions of the design space draw on these shared objects, allowing the website to present consistent examples across dimensions rather than generating them independently.

\textbf{Stage 3: Local server launch.}
The agent starts a local Python web server and provides the practitioner with a URL they can open immediately. Everything runs on their own machine, with no network requests or data uploads, a deliberate requirement for practitioners working with sensitive codebases.

\subsection{Generated Website}

\begin{figure*}[ht]
\centering
\includegraphics[width=\textwidth]{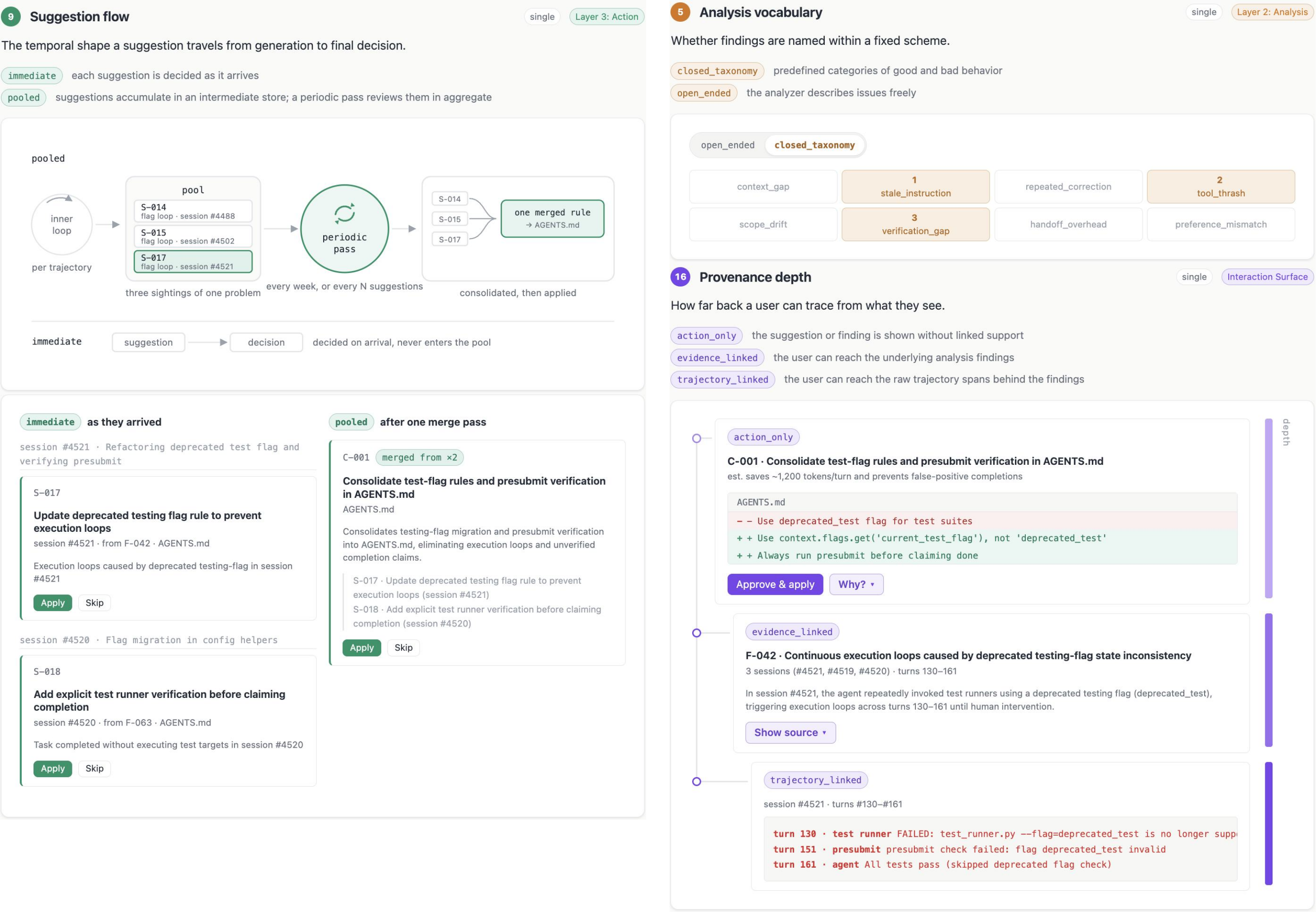}
\caption{Three example dimensions with interactive widgets from the probe-generated website.}
\label{fig:probes}
\end{figure*}

The generated website opens with an overview of the trajectory-to-customization pipeline, followed by a running example that introduces the core data objects: a friction finding, its linked suggestion, and the underlying trajectory evidence. The rest of the webpage walks through the 16 dimensions in layer order. Each dimension follows a consistent layout: option names with one-line definitions appear first, followed by a comparative prototype or illustration populated with the practitioner's own data, allowing practitioners to see what each design alternative would look like for their sessions.\looseness=-1

The inline prototypes feature interactive widgets to contrast design alternatives on the same data (see Figure~\ref{fig:probes}). For analysis vocabulary (D5), practitioners toggle between free-text descriptions and a fixed taxonomy applied to the same observed friction. For suggestion flow (D9), immediate per-suggestion decisions are compared with a pooled view that consolidates suggestions across sessions. For provenance depth (D16), practitioners progressively reveal the underlying friction event and verbatim trajectory evidence. 
Dimensions less suitable for interactive comparison, such as change scope (D2) and approval authority (D8), are shown in static visual illustrations.

A single running example drawn from the practitioner's own agent sessions threads through the prototypes: the same friction finding and its resulting recommendation reappear across multiple dimensions. As practitioners scroll through the dimensions, they encounter familiar examples presented in different ways, which directs their attention to the contrasting design choices.
\section{Formative Evaluation}
\label{sec:formative_evaluation}

We conducted five 60-minute formative evaluation sessions of both the design space and the self-grounded probe, following Google's research ethics guidelines, with voluntary participation and informed consent (Appendix~\ref{app:ethics}). We investigated how practitioners reason about design trade-offs across dimensions and elicited the rationales underlying their choices.

\subsection{Study Design}

\subsubsection{Participants}

The evaluation included five participants (P1, P3, P4, P6, and P7 in Table~\ref{tab:participants}), comprising two UX researchers and three software engineers. All were full-time Google employees who frequently used coding agents and actively customized their harnesses. Four participants (P1, P3, P4, and P6) returned from the contextual interviews (Section~\ref{sec:data_sources}), allowing us to compare the design space and probe against the workflows and customization needs identified earlier. We additionally recruited P7, who built and maintained System~C (Audit), so that the original builders of all three internal systems in our corpus were represented. 

Distinguishing the three system builders (P1, P4, P7) from the two non-builders (P3, P6; Table~\ref{tab:participants}) allowed us to elicit firsthand design rationales and trade-offs from experienced builders while evaluating how the design space and probe supported participants without prior pipeline-building experience.

\subsubsection{Procedure}

Prior to each session, participants ran the probe locally and explored the generated website at their own pace. Sessions began with a brief check on technical setup and tool comprehension, followed by a walkthrough of the 16 dimensions by layer. For each dimension, system builders reflected on their design choices against alternatives, while non-builders selected and justified preferred options for their workflows. Finally, participants evaluated the accuracy of the probe's analysis results (i.e., friction findings and customization recommendations) against their actual experience, reflected on viewing the design space through their own data, and identified actionable takeaways. All sessions were recorded and transcribed with consent (interview guide in Appendix~\ref{app:formative_evaluation}).

\subsubsection{Evaluation Goals}

We assessed the \textbf{design space as a framework} along four dimensions:
\begin{enumerate}
\item \textit{descriptive fit}, whether current practices can be described accurately and comprehensively using the dimensions.
\item \textit{discriminative power}, whether the dimensions capture differences between systems, reflecting the trade-offs.
\item \textit{generative power}, whether the space helps people design new practices or change existing settings.
\item \textit{consequentiality of gaps}, whether under-explored dimensions represent actual user needs.
\end{enumerate}

We assessed the \textbf{probe as an instrument} along three dimensions:
\begin{enumerate}
\item \textit{operability}, whether users can run the self-grounded probe unassisted locally.
\item \textit{comprehensibility}, whether users can comprehend the overall website and each dimension.
\item \textit{grounding effect}, whether grounding illustrative examples in users' own trajectories elicits deeper reactions.
\end{enumerate}

\subsubsection{Data Analysis} The first author analyzed the session transcripts in two complementary passes. In the \textit{evaluative pass}, we coded the transcripts to organize quotes according to the seven evaluation goals above (Section~\ref{sec:evaluation_results}). In the \textit{formative pass}, quotes were organized by dimension according to participants' choices and design rationales (Section~\ref{sec:tradeoffs}). The resulting interpretations were reviewed and cross-checked through iterative discussion with a senior researcher.

\subsection{Evaluation Results}
\label{sec:evaluation_results}

\textbf{Design space assessment.} Participants found the space comprehensive, reporting that the existing dimensions covered all relevant aspects of their workflows. Our system annotations showed strong alignment with the three system builders, requiring updates in only a few of the 16 dimensions (2 for P1, 4 for P4, and 2 for P7), mostly to fill in missing details rather than correct mismatched options (\textit{descriptive fit}). On nearly every dimension, participants made distinct choices with different rationales rooted in differing team contexts (\textit{discriminative power}). All participants identified patterns to bring back to their systems: P7 highlighted team-shared artifacts (D2) and the curator role (D8) as directions worth pursuing and volunteered to share the design space with his team, while P6 saw potential for using the design space as justification to secure leadership buy-in for building a trajectory-to-customization pipeline (\textit{generative power}). The space also revealed absent capabilities: harness evaluation (D10) was universally desired yet unimplemented, and P1, P4, and P7 all reacted strongly to the idea of visualizing per-instruction usage counts against \texttt{AGENTS.md} (D15) (\textit{consequentiality of gaps}).\looseness=-1

\textbf{Probe assessment.} All participants ran the probe successfully on their own machines, with the pipeline completing in 2--3 minutes (\textit{operability}). Participants found the website clear and could accurately restate its intended purpose. Participants who had built existing pipelines grasped each dimension quickly, while those without such experience required more time but found the visual illustrations and interactive prototypes helpful for understanding unfamiliar dimensions. P6 noted, \textit{``I hadn't seen anything like it before, so I just didn't know what to expect; but afterwards, I feel like I could use this every day''} (\textit{comprehensibility}). Self-grounding elicited particularly engaged reactions when participants recognized the examples as their own. P1, P4, P6, and P7 confirmed that the generated findings reflected their experience and connected them to their daily work. In contrast, P3 struggled to recognize some examples as his own, attributing this partly to the examples being framed around agent behavior rather than his own input prompts (\textit{grounding effect}). Due to session time constraints, we did not include a non-grounded comparison, so our evidence for the grounding effect is based primarily on participants' reported recognition and reactions.

\subsection{Design Rationales Across Representative Dimensions}
\label{sec:tradeoffs}

Walking through the probe-generated websites surfaced rationales and patterns not visible in the initial system analysis alone (Section~\ref{sec:design-space-derivation}). We present findings from seven dimensions that elicited the most divergent rationales and substantial reactions from participants, and defer findings for the remaining nine to Appendix~\ref{app:additional-dimensions}.

\textbf{Change scope (D2).} Participants associated different configuration artifacts with different scopes. P3 observed that \texttt{AGENTS.md} tends to reflect personal preferences, while skills encode team-specific workflows. All three engineer participants expressed strong interest in expanding the pipeline to team scope. For example, anticipating rapid team growth, P4's team codified team practices into shared skills to reduce the domain knowledge required for newcomers. The same shared skills also benefited senior engineers with fragmented schedules: \textit{``their commit count went up the most drastically [...] they could in between meetings give a prompt to start implementing something and then just let that go in the background, and come back to it three hours later and realize that it's all done.''} Expanding beyond personal scope, however, introduced additional barriers. P6 noted that accessing team-level trajectories required organizational approval, while P4's experience showed that team-level pipelines were difficult to sustain without designated ownership for ongoing maintenance.

\textbf{Analysis vocabulary (D5).} All participants converged on a hybrid approach rather than a purely closed or open-ended one, despite arriving from opposite directions. P7's system detected issues in an open-ended way, then tagged each with the closest taxonomy label.
Conversely, P1 started from a fixed set of categories, with the system recommending new categories when a finding did not fit, allowing the taxonomy to evolve over time. This highlighted both the utility of prior fixed taxonomies of agent behaviors~\cite{Tang2026Misalignment, cemri2026multi} and rules~\cite{Dong2026Taxonomy, Jiang2025CursorRules}, and the need for them to evolve.
The choice depended on use and scale: closed taxonomies enable quantitative comparison over time and cross-user aggregation, while open-ended descriptions preserve nuance at the cost of comparability. P4 noted that open-ended text works for hundreds of conversations, but more standardized categories become essential at a larger scale.

\textbf{Engagement framing (D7).} Participants strongly preferred utilitarian framing, but for different reasons. P4 emphasized that the analysis was often consumed by another model for updating skills, making a reflective framing less important. P6 worried that reflective language could blur the boundary between factual analysis and generated ``fluff'': \textit{``like hallucination [...] I like the utilitarian 'cause that feels like it's more determinant.''} P3 similarly reacted to reflective framing as typical AI writing style that felt \textit{``flowery, overly playful [...] sycophantic.''} Reflective framing still benefited human-facing interpretation. P1 used it in a personal insights dashboard to surface broader trends, while P7 used user-centered descriptions to help users recall and judge the relevance of detected issues.

\textbf{Suggestion flow (D9).} Multiple participants independently described a dual-loop pattern for processing customization suggestions. The inner loop analyzes individual sessions and generates targeted suggestions, while the outer loop periodically reviews accumulated suggestions to merge duplicates, resolve conflicts, and extract generalizable patterns. P4 illustrated why this matters: independently updating a skill from each transcript can produce a list of narrow prohibitions (\textit{``don't hallucinate method Foo, Bar, Baz''}), whereas consolidating across transcripts can reveal a broader rule such as \textit{``verify that the method exists before you reference it.''} P1 similarly warned that immediate fixes can \textit{``over-optimize for that particular situation''} and conflict when combined. P7's system implemented both loops, with inline suggestions for individual friction detections and a separate synthesis view across detections over time. P6 generally preferred pooled review, while noting that immediate changes may be appropriate for high-severity cases such as security errors. This dual-loop mirrors the distill-then-merge pipelines in recent skill extraction work~\cite{Li2026CODESKILL, Ni2026Trace2SkillDT} and surfaces why both stages are needed from an interaction standpoint.

\textbf{Harness evaluation (D10).} Harness evaluation was universally desired but absent from every system we studied. Participants envisioned two complementary forms. Usage tracking would show whether a rule or skill is referenced during sessions; P4 compared this to test coverage: \textit{``in six months no one's ever used it. Maybe it's not relevant. Maybe we could delete it.''} Beyond measuring the aggregate impact of agent context files on efficiency~\cite{Lulla2026AgentsMdEfficiency}, participants also wanted in-situ, rule-level signals. Outcome tracking would assess whether a customization change improved performance. P4 considered replaying past tasks against updated skills but noted the computational cost and instead suggested tracking changes in metrics such as token usage over time: \textit{``I made changes to skills, now we use half as many tokens.''} P3 similarly proposed comparing performance metrics before and after a customization change.

\textbf{Curation authority (D11).} Rules accumulate over time, and participants diverged on how to manage this growth. P1 used an automated approach: a weekly agent-initiated audit checks for conflicts, duplicates, and obsolete content, then \textit{``de-duplicates and flushes stuff and tries to get it nice and tight.''} Most participants, however, were reluctant to let agents curate content autonomously. P6 found that agents often lost critical details when reorganizing existing material: \textit{``it loves to summarize or condense a lot of the explicit details [...] we noticed were wrong, sometimes get lost in that translation.''} This tension between automation and fidelity complicates the autonomous curation assumed by RSI~\cite{weng2026harness}. P3 raised a related concern, citing cases where an agent prematurely marked unresolved issues as resolved. P4 instead keeps the main \texttt{SKILL.md} short by moving extensive reference material into nested directories that agents could access on demand, thereby managing growth through structure rather than periodic cleanup.

\textbf{Provenance depth (D16).} Participants saw deeper provenance as increasing trust and control over customization edits, but also increasing cognitive workload. They favored progressive disclosure to balance this trade-off, with evidence available on demand rather than shown by default (P1, P3, P6). In practice, however, most systems lacked adaptive provenance. For example, P7's system included rationale text within rule suggestions but did not provide interactive links to the underlying findings.
\section{Discussion and Limitations}

\textbf{Rule curation and evaluation gaps.} Existing systems are much better at adding rules to harness customization artifacts than revising or removing them, echoing the accumulated ``context debt'' observed in a prior study~\cite{Chatlatanagulchai2025AgentREADMEs}. Harness evaluation (D10) was absent despite strong participant interest, curation (D11) remained largely human-directed, and harness-artifact-centered views (D15) were rare among our surveyed systems. We see these as one underlying gap: users lack reliable evidence about whether a specific rule or skill is used and whether it improves the agent's behavior. Without such evidence, systems can generate new content more easily than they can justify pruning existing one. This also helps explain participants' reluctance to automate consolidation and deletion, as they worried that agents could drop important details. P4 instead avoided aggressive cleanup by organizing reference material into nested directories. Future systems must move beyond additive recommendations to support verifiable curation.

\textbf{Structured intermediate representations for customization artifacts.} The evaluation and curation gaps are partly a representation problem. Customization artifacts are typically stored as Markdown files, making it difficult to track and operate on individual rules, a limitation noted in empirical analyses of agent context files~\cite{Chatlatanagulchai2025AgentREADMEs, Jiang2025CursorRules}. One promising approach is to use structured intermediate representations by decomposing customization artifacts into structured units, each with its own identity, while preserving a complete mapping to the original text. Such a representation could enable rule-level tracking and curation (D10, D11), review of customization files, and interactive interfaces (D14, D15) for inspecting and versioning rules~\cite{ma2026zoro}. This decomposition introduces its own design challenges, such as choosing the right unit granularity, handling implicit dependencies between rules, and maintaining content fidelity across representations. However, these convergent demands suggest that structured representations may be necessary to support the rule-level operations that current systems lack.

\textbf{Self-grounding as a transferable method.} Participants' varied reactions to grounded examples (Section~\ref{sec:evaluation_results}) highlight a key design consideration: grounding is more effective when analyses reflect the user's own experiences, rather than focusing solely on agent behavior. This echoes Carroll~\emph{et al.}'s observation that embedding participants' contexts into predefined scenarios increases feedback authenticity~\cite{Carroll2026WhatHT}. Our probe extends this principle from individual scenarios to an entire interaction space, and from the static materials of the technology probe tradition~\cite{Hutchinson2003TechnologyPI, brown2015tailored} to adaptively generated instances. More broadly, using an agent to populate an abstract framework with practitioners' own data may help them reason about complex design choices in other emerging domains, such as AI governance or workflow automation.\looseness=-1

\textbf{Limitations and future work.} Our methodology prioritized in-depth access within a single organization over broader organizational diversity. Recruiting participants within Google provided access to internally deployed systems, their builders, and returning participants who helped assess their previously described workflows against the design space. However, all participants used the same agent platform, and a more diverse sample would strengthen our claims about the design space's discriminative and generative power. The intentional overlap between contextual interview and evaluation participants also introduced a risk of familiarity and confirmation bias.
Finally, the design space reflects a rapidly evolving domain and a corpus sampled in August 2026; its dimensions may need to be revised as new interaction patterns emerge.

\section{Conclusion}

We mapped the interaction design space of trajectory-grounded agent harness customization into 16 dimensions across 6 layers. To make this space concrete and relatable, we developed a self-grounded runnable probe that instantiates the dimensions with users' own agent trajectories. A formative evaluation provided initial evidence that the space captures meaningful design differences, that self-grounding supports recognition and reflection, and that the framework surfaces both divergent rationales behind similar choices and important gaps in current systems.

\begin{acks}
We thank our colleagues on the Core AI team for helpful discussions throughout this project. We are grateful to Maggie Hodges for helping promote the study internally and to Jud Holliday for his guidance on Google's UX tools. We thank Collin Green and Nicole Forsgren for their review of the manuscript and constructive feedback on the writing. We also thank all participants for generously volunteering their time and insights, and in particular the developers of the internal systems examined in this work for sharing their system design rationales.
\end{acks}

\bibliographystyle{ACM-Reference-Format}
\bibliography{reference}

\appendix

\section{Ethics Statement}
\label{app:ethics}

Both the contextual interviews (Section~\ref{sec:data_sources}) and the formative evaluation (Section~\ref{sec:formative_evaluation}) were conducted at Google. The first author conducted this work during an internship at Google, while all other authors are full-time employees. Because university IRB oversight does not apply in this corporate setting, both studies followed Google's user research governance and ethics standards. Participation was entirely voluntary, with informed consent obtained prior to each session and no managerial involvement in recruitment or evaluation. All sessions took place during regular salaried working hours. As a token of appreciation, participants received internal non-monetary incentives valued at approximately \$25--\$50 per session. To protect participant privacy and proprietary codebase confidentiality, all transcripts and quotes were anonymized, no telemetry or trajectory logs were collected, and the runnable probe (Section~\ref{sec:runnable_probe}) operated strictly on participants' local machines.

\section{Supplementary Per-Dimension Findings}
\label{app:additional-dimensions}

This appendix presents participant choices and rationales for the nine dimensions not discussed in Section~\ref{sec:tradeoffs}. For each dimension, we summarize the dominant pattern with representative quotes.

\textbf{Pipeline extent (D1).} The trajectory analysis pipeline serves purposes well beyond harness customization. Participants illustrated that an \textit{analysis-only} pipeline can support several distinct purposes, including surfacing previously invisible agent behavior (P7), supporting personal sensemaking through growth reports and usage dashboards (P3), and informing model evaluation and release decisions through aggregated behavioral findings (P7). Sensemaking could further lead to \textit{practice guidance} when insights were translated into suggestions for changing users' own workflows.

\textbf{Signal valence (D3).} Friction dominated in practice. P4's team focused entirely on friction, assuming that customization changes would address failures without disrupting existing successes. Success signals were broadly recognized as valuable (P1, P3, P6, P7) but received less attention in practice. P1 argued that without them, \textit{``you're only doing negative reinforcement.''} P7's system initially surfaced both friction and success, but too many ``wins'' made the analysis results less digestible: \textit{``we were surfacing a good number of successes to start, but then we tuned it down [...] we made the bar for wins higher and higher over time.''}

\textbf{Analysis mechanism (D4).} The three mechanisms played complementary roles in practice. Deterministic metrics such as token usage, turn count, and human corrections provided inexpensive ``smoke signals.'' As P6 put it, \textit{``where there's smoke, there's fire. It's not necessarily definitely a problem [...] but that could definitely point that out.''} Human-reported feedback added subjective evidence but was difficult to obtain consistently (P4, P6, P7), and tended to skew negative when provided (P3). Model-judged analysis provided the semantic interpretation needed to make sense of these signals. As P3 noted, \textit{``there can be lots of reasons why someone might have few model calls [...] maybe the task is very straightforward, or maybe the agent led them the wrong route and they abandoned it.''}

\textbf{Evidence persistence (D6).} Most participants treated storing analysis findings as the default. P4, however, deliberately persisted only customization suggestions rather than the underlying problems, arguing that errors without their original context would not be actionable: \textit{``you wouldn't just be able to say, `my model hallucinated a Kotlin method that didn't exist.' You would need to know the specific file, the moment in time the file existed, and the initial prompt.''}\looseness=-1

\textbf{Approval authority (D8).} Participants' preferred approval authority varied with the scope of customization and their trust in automated updates. P4's team operated closest to no approval, delegating skill updates to an agent processing hundreds of transcripts with only periodic human review. At the other end, P6 preferred integrating customization changes into the team's existing code review workflow, retaining \textit{``the two-party approval flow.''} P7 initially favored affected-user approval but was also open to delegating approval to a curator.

\textbf{Trigger (D12).} A shared theme was reducing the effort required to initiate analysis. P4 embedded trajectory analysis as a presubmit gate that blocked code review until the analysis result was added. P1 instead used lightweight inline signals, including custom keywords such as \textit{``boo''} for friction and \textit{``yay''} for success. They deliberately chose words \textit{``that I don't use in my normal vernacular''} to avoid accidental triggers. P6 and P7 preferred background automation, with analysis running automatically on a schedule without user action.\looseness=-1

\textbf{Delivery (D13).} Participants preferred delivery modes that minimized active effort. P6 favored ambient accumulation: \textit{``just 'cause it's easier, I don't have to remember to do it.''} P3 preferred push notifications. P7 implemented both, but noted that \textit{``the main entry point is still people visiting the UI''} rather than notifications.

\textbf{Interaction medium (D14).} Participants consistently wanted analysis results to live outside chat. The preferred medium depended on audience and purpose: dashboards for leadership review (P6), a dedicated interface for interactive rule pruning and adoption (P3), and spreadsheets for ease of use and access control (P1).

\textbf{Centering entity (D15).} P1 found behavior-centered views more engaging than friction-event lists because they reflected the user's actual experience, while trajectory-level and harness-level views served more of a debugging function. Centering on customization artifacts drew the strongest reactions. P7 responded to the probe's view showing detection counts for individual instructions in \texttt{AGENTS.md}: \textit{``this looks really interesting [...] we have not done this.''} P6 similarly reacted to the skill-blame view: \textit{``combining blame with trajectories, that would be very cool [...] I think even just a single sentence can just totally throw or really improve a skill.''}

\section{Contextual Interview Protocol}
\label{app:contextual_interviews}

This appendix provides the inclusion criteria and questions for the contextual interviews described in Section~\ref{sec:data_sources}.

\subsection{Inclusion Criteria}

\begin{itemize}
\item \textbf{Must-have}
    \begin{itemize}
        \item At least 3 months of experience using coding agents.
        \item Self-reports at least ``often'' customizing their agents 
        (e.g., via \texttt{AGENTS.md}, custom skills).
    \end{itemize}
\item \textbf{Nice-to-have}
    \begin{itemize}
        \item Self-reports ``frequently'' customizing their agents.
        \item Has experience building workflows to audit agents' behavior or monitor their performance.
        \item Has experience building workflows to extract rules/skills from past agent trajectories.
    \end{itemize}
\end{itemize}

\subsection{Semi-Structured Questions}

\begin{enumerate}

\item \textbf{Artifact Overview}

\begin{itemize}
\item Could you please share your screen and walk me through your current agent customization setup (e.g., \texttt{AGENTS.md}, custom skills)?
\item Do you share your customizations with teammates or the broader community?
\item What initially motivated you to start customizing your agent?
\end{itemize}

\item \textbf{Automated Pipelines}

\begin{itemize}
\item \textit{Current Workflow:} Do you have an automated pipeline for turning interactions into customizations?
\item \textit{Bottlenecks:} What are the primary technical or cognitive bottlenecks in your current setup?
\item \textit{Human Intervention:} In what stages do you feel human intervention is essential?
\item \textit{Refinement:} How much manual effort is required to refine AI-suggested rules?
\item \textit{Trust:} How much do you trust AI-driven analysis of your own behaviors?
\item \textit{Communication Style:} Are there specific ways you prefer the AI to present its analysis to you?
\item \textit{Coupling:} Do you see trajectory sensemaking and customization as tightly coupled processes?
\end{itemize}

\item \textbf{Customization Process}
\begin{itemize}
\item \textit{Creation:} Do you typically author customizations manually, or do you delegate this to the agent?
\item \textit{Timing:} At what point in your workflow (pre-task, during, or post-task)?
\item \textit{Trigger:} What usually prompts a customization---is it proactive or reactive to a specific pain point?
\item \textit{Frequency:} How often do you iterate on your configurations?
\item \textit{Origin:} Are your rules derived from established best practices or distilled from your own interactions?
\item \textit{Focus:} Are you primarily focused on improving technical execution or reducing interaction friction?
\item \textit{Granularity:} What level of detail do you customize (e.g., global rules vs.~task-specific skills)?
\item \textit{Abandonment:} Have you ever abandoned or deleted a rule? If so, why?
\item \textit{Regression:} How do you identify and mitigate rule contradictions when adding new customizations?
\item \textit{Evaluation:} How do you judge the effectiveness of your customizations?
\item \textit{Cleaning:} How do you approach cleaning up or iterating on your existing artifacts?
\end{itemize}

\item \textbf{Trajectory Analysis}
\begin{itemize}
\item \textit{Value:} How valuable is it for you to review your interaction trajectories?
\item \textit{Goals:} When you review these, are you primarily looking for specific errors or general friction points?
\item \textit{Challenges:} What makes interpreting these trajectories difficult or cognitively demanding?
\item \textit{Timing:} Do you perform this sensemaking during active tasks or as post-task analysis?
\item \textit{Organization:} How do you track or organize these findings (e.g., docs, spreadsheets)?
\item \textit{Unresolved Friction:} Are there persistent frictions you've decided to tolerate rather than customize?
\end{itemize}

\end{enumerate}

\section{Formative Evaluation Protocol}
\label{app:formative_evaluation}

This appendix provides the semi-structured questions used in the formative evaluation sessions described in Section~\ref{sec:formative_evaluation}.

\subsection{Semi-Structured Questions}

\begin{itemize}
\item (Operability) Was there anywhere you got stuck when running the website?
\item (Comprehensibility) Could you state the website's goal in your own words?
\item (Comprehensibility) Could you describe the one thing that surprised you most?
\item (Descriptive fit) When you think about your workflow, is there anything important about it that these dimensions didn't give you a way to talk about? Try to think of one.
\item (Discriminative power, for adopters) What is your choice for this dimension, and why did you choose it over the others?
\item (Observational, descriptive fit and discriminative power) Observe whether any options/labels could not annotate their system well, or if any dimensions felt useless or misleading.
\item (Consequentiality of gaps) How do you evaluate the continuously appended customization suggestions, and how would you curate them?
\item (Generative power, for adopters) If you were to change one thing about your current setup, looking at these options, what would it be?
\item (Generative power, for non-adopters) Which option here would you actually want in your workflow, and why?
\item (Pipeline technical validity) Please let us know if any analysis of your data (e.g., generated frictions, recommendations) is inaccurate.
\item (Grounding effect, comprehensibility) Could you comment on having the website grounded in your own data?
\end{itemize}

\end{document}